\documentclass[conference,10pt]{IEEEtran}
\usepackage{kotex}                 
\usepackage{graphicx,xcolor}
\usepackage{amsmath,amssymb}
\usepackage{booktabs,multirow,array}
\usepackage{url}
\usepackage[hidelinks]{hyperref}
\usepackage{tcolorbox}

\usepackage{xspace}
\newcommand{\sys}{\textsc{Rocade}\xspace}

\makeatletter
\g@addto@macro\normalsize{%
  \setlength\abovedisplayskip{4pt plus 1pt minus 1pt}%
  \setlength\belowdisplayskip{4pt plus 1pt minus 1pt}%
  \setlength\abovedisplayshortskip{2pt plus 1pt minus 1pt}%
  \setlength\belowdisplayshortskip{2pt plus 1pt minus 1pt}%
}

\graphicspath{{figures/}}
\newcommand{\sysname}{\sys}     

\newcounter{takeaway}
\newcommand{\takeaway}[1]{%
  \refstepcounter{takeaway}%
  \begin{tcolorbox}[
    colback=white,
    colframe=black,
    boxrule=0pt,
    toprule=0.8pt,
    bottomrule=0.8pt,
    sharp corners,
    boxsep=0pt,
    left=0pt,
    right=0pt,
    top=1.5pt,
    bottom=1.5pt,
    before skip=3pt,
    after skip=3pt
  ]
  \textbf{Takeaway~\thetakeaway.} #1
  \end{tcolorbox}%
}
\newif\iftodo \todotrue
\makeatletter
\newcounter{todoctr}
\newcommand{\todolist@}{}
\newcommand{\todo}[1]{\iftodo\stepcounter{todoctr}\textcolor{red}{\textsuperscript{[T\arabic{todoctr}]}}%
  \begingroup\edef\x{\endgroup\noexpand\g@addto@macro\noexpand\todolist@{\noexpand\item[{[T\arabic{todoctr}]}]}}\x
  \g@addto@macro\todolist@{#1}\fi}
\newcommand{\printtodolist}{\iftodo\ifnum\value{todoctr}>0 \onecolumn
  {\noindent\large\bfseries 확인이 남은 것 (제출 전에 빠지는 쪽)}\par\medskip
  {\small\begin{description}\setlength{\itemsep}{0pt}\todolist@\end{description}}\fi\fi}
\makeatother

\IEEEoverridecommandlockouts

\title{Characterizing and Predicting Stage Contention in Heterogeneous Vision-Language-Action Serving}

\author{
\IEEEauthorblockN{Jiyoung Jeong\IEEEauthorrefmark{1}, Yelim Han\IEEEauthorrefmark{1}, Sanghyeon Lee, Hongbeen Kim, and Jaehyuk Huh}
\IEEEauthorblockA{\textit{School of Computing, KAIST}\\
Daejeon, Republic of Korea\\
\{jyjeong, ylhan, leesh6796, hbkim\}@casys.kaist.ac.kr, jhhuh@kaist.ac.kr}
\thanks{\IEEEauthorrefmark{1}These authors contributed equally to this work.}
}

\begin{document}
\maketitle
\thispagestyle{plain}

\begin{abstract}
Robot factories offload heterogeneous vision-language-action (VLA) inference to shared multi-GPU servers under strict latency service-level objectives (SLOs).
Executing one stage at a time underutilizes streaming multiprocessors and stalls urgent requests.
Although overlapping heterogeneous stages reclaims idle GPU capacity, it introduces asymmetric interference across combinations too numerous to profile.
Our characterization of VLA serving reveals that this interference decomposes into per-stage properties when multiple stages run concurrently under CUDA stream priorities.
We present \sys, a multi-GPU serving system that calibrates each stage against a small reference pool to predict slowdowns for unseen overlaps, guiding cross-GPU dispatch and priority-aware stage scheduling.
Across two datacenter GPU generations under heterogeneous multi-model fleets, \sys serves up to 2.62$\times$ as many robots as the strongest baseline while meeting per-variant latency SLOs.
\end{abstract}
\section{Introduction}
\label{sec:intro}

Vision-language-action (VLA) models translate visual observations and language instructions into a sequence of motor actions, called an action chunk~\cite{zitkovich2023rt2,kim2024openvla,black2025pi0,black2025pi05,nvidia2025groot}.
In a robot factory, equipping every robot with a datacenter-class GPU is costly, and dedicated onboard accelerators remain idle while each robot physically executes its action chunk~\cite{adamopoulos2026robion,jiang2026rosa}.
Factory deployments therefore offload VLA inference over low-latency local networks to a shared multi-GPU server.

Unlike bursty LLM workloads, factory VLA serving combines three distinct characteristics.
First, robots exhibit periodic arrivals at fixed control intervals, sending one request per control period.
Second, within each period, they enforce strict latency SLOs, as delayed action chunks become stale and stall physical control~\cite{adamopoulos2026robion}.
Third, deployments introduce heterogeneity across model architectures, task-specific variants, camera counts, and denoising steps~\cite{black2025pi0,nvidia2025groot,adamopoulos2026robion,jiang2026rosa}.

We characterize this heterogeneous workload and observe that each request runs distinct stages, typically a vision-language model (VLM) followed by an iterative action head.
When a GPU executes one stage at a time, low-parallelism action heads underutilize streaming multiprocessors (SMs).
At the same time, urgent requests with tight SLOs are forced to wait while a long VLM stage occupies the GPU, causing head-of-line (HoL) blocking.
While LLM serving optimizations seem promising, they fall short, as heterogeneity restricts continuous batching~\cite{yu2022orca,kwon2023vllm}, bidirectional attention prevents causal chunked prefill~\cite{agrawal2024sarathi}, and tensor parallelism~\cite{shoeybi2019megatron} adds synchronization latency across denoising steps.

Overlapping heterogeneous stages alleviates SM underutilization and HoL blocking, but introduces interference that leads to SLO violations.
Because stages across models have asymmetric resource demands, mixing complementary ones on a shared GPU maximizes utilization and throughput under SLOs.
However, this same asymmetry makes contention highly uneven, as an SM-heavy stage can severely slow concurrent stages while experiencing little slowdown itself.
The central challenge is therefore to exploit heterogeneous stage concurrency without violating per-request SLOs.

Addressing this challenge requires predicting slowdown prior to stage dispatch, but profiling every possible stage combination is impractical.
To preserve SLOs, the scheduler must estimate whether the added contention will cause any in-flight or incoming request to miss its deadline.
Because slowdown depends on the exact set of concurrent stages, arbitrary overlaps across heterogeneous models and execution configurations rapidly produce millions of combinations.
Prior VLA serving systems keep profiling tractable by confining overlap to synchronized VLM and action pairs~\cite{adamopoulos2026robion} or indexing single-model tables by per-type stage counts~\cite{zhang2026xinfer}, sacrificing either multi-way concurrency or model heterogeneity.

Our key insight is that interference across heterogeneous VLA stages can be predicted by characterizing each stage individually rather than profiling every combination.
Pairwise slowdown factorizes into a stage's sensitivity and the other stage's pressure.
When three or more stages overlap, interference accumulates in two modes, either saturating or compounding.
High-priority CUDA streams reduce slowdown and keep protected stages in a single saturating mode.
Building on these findings, we present \sys, an interference-aware multi-GPU VLA serving system that exploits stage-level concurrency while mitigating SLO violations.

To predict interference without exhaustive profiling, \sys calibrates each stage solely against a small pool of fixed reference stages.
From these runs, \sys fits a compact profile capturing how strongly a stage slows other stages, how sensitive it is to contention, and how stream priority affects its execution.
At runtime, \sys combines active stage profiles to predict slowdowns for unseen overlaps on the fly, and supports a new VLA architecture by adding only two reference stages.

Using these predictions, \sys coordinates request placement, stage timing, and stream priority across and within GPUs.
Across GPUs, a central dispatcher simulates incoming requests on lightweight shadow models to minimize predicted deadline misses.
Within each GPU, an asynchronous scheduler uses predicted finish times to launch a pending stage immediately, place an urgent one on a high-priority stream, or briefly defer it.

We evaluate \sys across two datacenter GPU generations with robots running heterogeneous VLA models.
\sys serves up to 2.62$\times$ as many robots as sequential baselines while meeting per-model SLOs and raising SM utilization to 81\%.
The contributions of this paper are as follows:
\begin{itemize}
    \item We characterize heterogeneous VLA serving, showing how stage-level bottlenecks and asymmetric contention limit GPU utilization under latency SLOs.
    \item We uncover predictable interference structure and propose a reference-calibrated slowdown model for unseen overlaps using per-stage profiles.
    \item We design and evaluate \sys, a multi-GPU VLA serving system coordinating dispatch and stage scheduling to maximize the number of robots served under SLOs.
\end{itemize}

\section{Background}
\label{sec:background}

\subsection{VLA models and execution stages}
Vision-language-action (VLA) models adapt pretrained vision-language backbones into robot control policies that map camera images, language instructions, and robot proprioceptive states to motor actions~\cite{zitkovich2023rt2,kim2024openvla,black2025pi0,black2025pi05,nvidia2025groot}. VLA architectures fall into two families: autoregressive models (e.g., RT-2~\cite{zitkovich2023rt2}, OpenVLA~\cite{kim2024openvla}, $\pi_0$-FAST~\cite{pertsch2025fast}) that decode discrete action tokens sequentially, and flow-matching or diffusion models (e.g., $\pi_0$~\cite{black2025pi0}, $\pi_{0.5}$~\cite{black2025pi05}, GR00T N1~\cite{nvidia2025groot}) that refine continuous action trajectories over fixed denoising steps. 

\begin{figure}[t]
    \centering
    \includegraphics[width=1\linewidth]{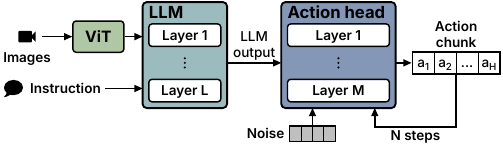}
    \caption{The three stages comprising a flow-matching VLA.}
    \label{fig:vla_pipeline}
\end{figure}

This paper focuses on flow-matching VLAs---specifically $\pi_{0.5}$ and GR00T N1.7~\cite{nvidia2026groot17}---which are widely used for low-latency continuous control.
As shown in Fig.~\ref{fig:vla_pipeline}, a flow-matching VLA processes each request through three sequential stages: (1) a \textbf{ViT} encodes multi-camera images into visual tokens; (2) an \textbf{LLM} performs a single forward pass over the visual and language tokens without autoregressive decoding; and (3) an \textbf{action head} runs fixed denoising steps conditioned on the LLM output to generate an \emph{action chunk}~\cite{zhao2023act}.

Unlike text-only LLMs, VLAs exhibit two workload properties. First, they are compact (1--5B parameters, requiring up to 10\,GB at 16-bit precision~\cite{adamopoulos2026robion}), allowing multiple models to reside in single-GPU memory. Second, per-request compute is deterministic upon arrival: camera count fixes visual token length, instructions are short and known at arrival, and denoising step counts are constant.

\subsection{VLA serving for factory robot fleets}
Strict power, payload, and cost budgets prevent equipping every robot with a high-end GPU~\cite{pohland2026offload,adamopoulos2026robion,jiang2026rosa}, and dedicated onboard accelerators remain underutilized while the robot physically executes each action chunk~\cite{adamopoulos2026robion,jiang2026rosa}. Factory deployments therefore stream observations to a shared multi-GPU server, multiplexing requests across dozens of robots~\cite{adamopoulos2026robion,jiang2026rosa,ichnowski2023fogros2}. Although offloading incurs network overhead, well-provisioned on-premise networks (e.g., Wi-Fi~7) keep round-trip latencies to only a few milliseconds~\cite{carrascosa2022wifi7mlo,liu2023wifi6look,jiang2026rosa}, leaving server-side GPU inference as the dominant and controllable portion of end-to-end latency.

This multiplexed fleet workload differs from typical text-generation serving in three ways. First, robots exhibit \textbf{periodic arrivals}, requesting one action chunk per control period~\cite{black2025pi0,adamopoulos2026robion}. Load is therefore bounded by fleet size rather than prompt bursts. Second, the server handles \textbf{model and configuration heterogeneity} across an interleaved stream of diverse VLA architectures and task- or embodiment-specific fine-tuned variants~\cite{black2025pi0,nvidia2025groot,adamopoulos2026robion,jiang2026rosa}. Even identical weights can differ in camera counts~\cite{black2025pi0,nvidia2025groot,doshi2024crossformer} or denoising steps~\cite{black2025pi0,black2025rtc,jiang2026vlaperf}. Third, control requires \textbf{strict latency SLOs}, as late action chunks become stale and force robots to pause or act on outdated observations~\cite{adamopoulos2026robion}. Serving effectiveness is therefore governed by the maximum fleet size sustainable within per-request SLOs, rather than raw throughput.



\subsection{Existing VLA systems limit or avoid stage overlap}
Table~\ref{tab:existing_serving} summarizes existing serving approaches. General sequential and LLM serving systems~\cite{yu2022orca,agrawal2024sarathi,shoeybi2019megatron} do not overlap VLA stages within a GPU. Among recent VLA systems, ROSA~\cite{jiang2026rosa} schedules fleets across GPUs, but avoids interference by running one model per GPU sequentially. Robion~\cite{adamopoulos2026robion} co-locates models with two-stage locksteps and a pairwise lookup table (LUT), pairing one VLM stage with one action stage at a time. XInfer~\cite{zhang2026xinfer} unlocks asynchronous overlap, but targets a single model on one GPU with a per-model LUT that does not scale to multi-model, multi-batch, or multi-GPU serving. Overall, no existing system pairs unrestricted stage overlap with scalable interference modeling across heterogeneous models and multiple GPUs.

\begin{table}[t]
\centering
\caption{Comparison of existing serving approaches.}
\label{tab:existing_serving}
\scriptsize
\setlength{\tabcolsep}{2.8pt}
\begin{tabular}{@{}lcccc@{}}
\toprule
\textbf{Approach} & \textbf{Stage} & \textbf{Interference} & \textbf{Multi-Model} & \textbf{SLO-} \\
 & \textbf{Overlap} & \textbf{Modeling} & \textbf{per GPU} & \textbf{Aware} \\
\midrule
Sequential (JSQ / Split) & No & None & Partial & No \\
LLM Serving~\cite{yu2022orca,agrawal2024sarathi,shoeybi2019megatron} & No & None & Partial & Partial \\
ROSA~\cite{jiang2026rosa} & No & None & No & Yes \\
Robion~\cite{adamopoulos2026robion} & SM lockstep & 2-stage LUT & Pairwise & Yes \\
XInfer~\cite{zhang2026xinfer} & Dynamic & 1-model LUT & No & Yes \\
\textbf{\sysname{} (ours)} & \textbf{4-way async} & \textbf{Prediction model} & \textbf{Yes} & \textbf{Yes} \\
\bottomrule
\end{tabular}
\end{table}

\section{Analysis}
\label{sec:analysis}
\textbf{Methodology.} We profiled two BF16 flow-matching
VLAs---$\pi_{0.5}$~\cite{black2025pi05} (3 cameras, 10 denoising steps)
and GR00T N1.7~\cite{nvidia2025groot,nvidia2026groot17} (1 camera,
4 steps)---on an NVIDIA H100 SXM and an RTX PRO 6000 Blackwell Server
Edition.
Each has four variants: \emph{base}, \emph{fine-tuned},
\emph{camera-count}, and \emph{denoising-step}
(Section~\ref{sec:eval_setup}).
A \emph{stage setting} pairs a distinct stage with a batch size,
yielding 64 settings across the 16 distinct stages and batch sizes
1--4.
Unless noted otherwise, we report the base variants at batch size~1.
To minimize host launch overhead, we replayed each setting as a
PyTorch CUDA graph.
Stage latency was measured with CUDA events, while GPU counters were
sampled every 200\,$\mu$s via NVIDIA Nsight
Systems~\cite{nvidia2025nsight} without API or kernel tracing and
aligned with stage timestamps.

\subsection{Individual stages vary in latency and underutilize SMs}
\label{sec:analysis_sm}

\begin{figure}
    \centering
    \includegraphics[width=1\linewidth]{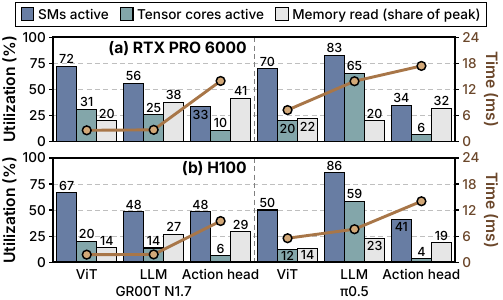}
    \caption{Standalone GPU utilization and latency of the six base
        VLA stages at batch size~1.
        Action heads have the highest latency but
        sustain under 50\% SM activity on both GPUs.
        Bars show GPU utilization (left axis), and the line shows
        stage latency (right axis) on (a)~RTX PRO 6000 and (b)~H100.}
    \label{fig:motiv_util}
\end{figure}

The six base VLA stages varied widely in latency, five of them underutilized SMs, and 68--83\% of total idle SM time accumulated during action-head execution.
Fig.~\ref{fig:motiv_util} shows the latency and GPU utilization of these six stages at batch size 1.
On H100, latency ranged from 1.7 to 14.0\,ms.
Among these stages, only $\pi_{0.5}$'s LLM approached SM saturation.
By contrast, across both GPUs, action heads occupied 45--73\% of GPU time but had only 33--48\% SM activity.
Because action heads ran longest and left more than half of the SMs inactive, they are the main target for improving GPU utilization.

This low SM activity is unlikely to result mainly from either kernel launch gaps or DRAM read bandwidth saturation.
Kernels ran for at least 95\% of stage execution time, and DRAM read bandwidth reached at most 41\% of peak.
These observations suggest that small VLA layers expose insufficient parallelism to occupy all SMs, leaving room for stage overlap across concurrent CUDA streams.

\takeaway{VLA stages vary widely in latency and SM utilization.
The resulting idle SM capacity presents opportunities for
overlapping stages from independent requests.}

\subsection{LLM serving optimizations do not apply to VLAs}
\begin{figure}
    \centering
    \includegraphics[width=1\linewidth]{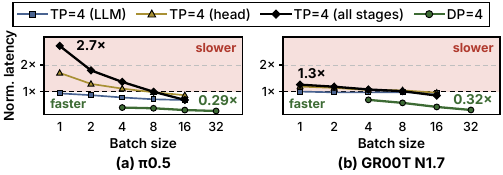}
    \caption{Latency of TP=4 and DP=4 normalized to single-GPU latency at each batch size (dashed line: $1\times$) for (a)~$\pi_{0.5}$ and (b)~GR00T N1.7 on four NVLink-connected H100 GPUs. Full-model TP slows batch-1 execution, while DP is fastest at batch sizes $\ge 4$.}
    \label{fig:TP_DP_4}
\end{figure}

While optimizations for LLM serving effectively improve GPU utilization, they do not translate well to flow-matching VLAs.
\emph{Continuous batching}~\cite{yu2022orca,kwon2023vllm}
adds incoming requests to active batches, but short denoising loops and model heterogeneity limit batching opportunities.
Flow-matching action heads finish 4--10 denoising steps in 9--17\,ms~\cite{adamopoulos2026robion}, while serving eight model variants restricts batch sharing to matching variants under tight SLOs.
\emph{Chunked prefill}~\cite{agrawal2024sarathi,agrawal2023sarathi}
splits long prefills to interleave requests, but LLM stages in VLA are short and bidirectional.
On an H100 GPU, GR00T N1.7's LLM stage takes only 1.8\,ms, leaving little room to chunk.
For $\pi_{0.5}$, causal chunking disrupts bidirectional attention, dropping LIBERO task success from 96.9\% to 
65.2\%.
\emph{Tensor parallelism (TP)}~\cite{shoeybi2019megatron} partitions individual operations across GPUs, but full-model TP hurts VLA serving across all evaluated batch sizes (Fig.~\ref{fig:TP_DP_4}).
On four NVLink-connected H100 GPUs, batch-1 latency reaches $2.71\times$ single-GPU latency for $\pi_{0.5}$, as iterative denoising triggers up to 360 all-reduces per request.
LLM-only TP yields little benefit, and at batch sizes $\ge 4$, DP outperforms all TP configurations; we therefore run each request on a single GPU.

\takeaway{LLM serving optimizations fail in robot serving due to tight SLOs, heterogeneity, and short bidirectional stages, which motivates stage overlap.}

\subsection{Stage Overlap Improves Throughput but Causes Asymmetric Interference}
\begin{figure}[t]
    \centering
    \includegraphics[width=\columnwidth]{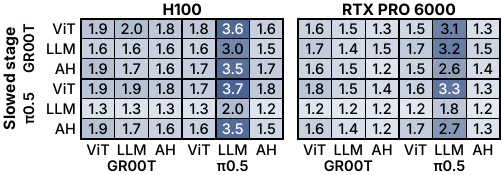}
    \caption{Pairwise slowdown of the six base stages on H100 and
    RTX PRO 6000 (batch size~1, normal-priority streams).
    Each cell shows the row stage's latency overlapped with the column
    stage, normalized to its standalone latency; darker shading indicates
    greater slowdown (AH: action head).}
    \label{fig:predict_overlap_pairs}
\end{figure}

Overlapping VLA stages can improve throughput by exploiting idle
GPU resources, but resource contention increases individual
stage latency.
To quantify this latency increase, we define \emph{slowdown} as
a stage's overlapped execution time divided by its standalone latency.
Slowdown was asymmetric across stages
(Fig.~\ref{fig:predict_overlap_pairs}).
Across both GPUs, $\pi_{0.5}$'s LLM reached 83--86\% SM activity
and left limited capacity for concurrent stages, slowing the other
five base stages by $2.6$--$3.7\times$ while experiencing only
$1.2$--$1.3\times$ slowdown beside them.
Slowdown also depended on which stages ran together.
Even with one co-running stage across the 64 stage settings,
a GR00T N1.7 action head slowed by up to $8.8\times$ and exceeded
its latency budget in some pairings.
Simply overlapping stages therefore makes it difficult to determine
whether latency SLOs will be met.

\takeaway{Because slowdown is asymmetric and varies across stage pairings, simply overlapping stages cannot guarantee that latency SLOs will be met.}

\section{Predicting Interference}
\label{sec:prediction}

As we showed in Section~\ref{sec:analysis}, both the utilization gains and slowdown costs of concurrent execution depend on which stages overlap.
\sysname{} therefore schedules requests at stage granularity and must predict each stage's slowdown before launch to protect SLOs.
Exhaustively profiling all two- to four-stage overlaps across our 64 stage settings is already impractical, and adding new models or variants compounds this cost combinatorially.
Instead, we build an empirical model that separates overlap slowdown into per-stage properties of the slowed stage and its \emph{neighbors} (other stages running concurrently on sibling CUDA streams), allowing each setting to be calibrated against a small reference pool.
Full prediction accuracy and profiling cost are evaluated in Section~\ref{sec:eval}.

\subsection{Pairwise Interference}
\label{sec:predict-pairwise}

We start with pairwise interference between two stages to establish a base per-stage formula before introducing multi-neighbor accumulation and stream priority.
Let $\sigma(i, j)$ denote the slowdown of stage~$i$ when overlapping with a single neighbor~$j$.
In Fig.~\ref{fig:predict_overlap_pairs}, pairwise slowdowns form distinct column-wise and row-wise shading patterns rather than scattering arbitrarily, pointing to two separate per-stage effects: neighbor interference strength and target vulnerability.

Along the columns, which neighbor a stage overlaps with governs the slowdown ranking: on H100, $\pi_{0.5}$'s LLM is the darkest column in every row ($3.0\text{--}3.7\times$ on the other five stages), and across all 4,096 pairs of the 64 stage settings, neighbor rankings remain nearly invariant regardless of the slowed stage (median rank correlation $0.96$).
We model this intrinsic interference strength as a scalar pressure~$p_j$, which broadly tracks standalone SM active ratio (Section~\ref{sec:analysis}).
Along the rows, each stage scales the same relative pattern uniformly---for example, $\pi_{0.5}$'s LLM is the lightest row throughout---which we model as a scalar sensitivity~$a_i$.

Because zero pressure yields no slowdown and sensitivity scales pressure, the simplest combined form is multiplicative:
\begin{equation}
\sigma(i, j) = 1 + a_i p_j.
\label{eq:pairwise}
\end{equation}
With two parameters per stage setting, Eq.~\eqref{eq:pairwise} fits all 4,096 pairs at $2.2\%$ median error, less than half the $5.2\%$ error of an additive form $1 + a_i + p_j$.
This factorization directly explains the asymmetry from Section~\ref{sec:analysis} ($\pi_{0.5}$'s LLM pairs the highest~$p_j$ with the lowest~$a_i$) and forms a linear special case of Bubble-Up's pressure--sensitivity model~\cite{mars2011bubbleup}.
Moreover, RTX~PRO~6000 (Fig.~\ref{fig:predict_overlap_pairs}, right) preserves the same column--row structure at slightly lower magnitudes, showing that the formula transfers across GPU generations.

\takeaway{Pairwise slowdown factorizes into stage sensitivity times neighbor pressure, fitting all 4,096 pairs from two numbers per stage setting with $2.2\%$ median error.}

\begin{figure}[t]
    \centering
    \includegraphics[width=\columnwidth]{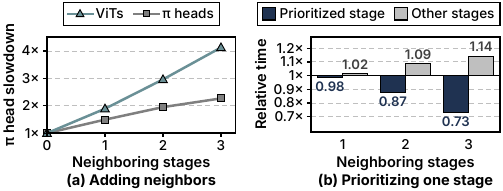}
    \caption{Multi-neighbor overlap on H100 vs.\ neighbor count.
    (a)~Slowdown of $\pi_{0.5}$'s action head with identical neighbors (ViTs or action heads).
    (b)~Median time across 64 settings for a \emph{Prioritized stage} (high-priority stream) and normal-priority neighbors (\emph{Other stages}), normalized to all-normal ($1\times$).}
    \label{fig:predict_accum}
\end{figure}

\subsection{Multi-Neighbor Interference and Priority}
\label{sec:predict-multi}

Because action heads sustain only 33--48\% SM activity (Section~\ref{sec:analysis_sm}), reclaiming idle SMs requires overlapping three or four stages concurrently, while protecting deadline-critical requests from the resulting slowdown motivates using a high-priority CUDA stream.
We therefore extend Eq.~\eqref{eq:pairwise} to multi-neighbor accumulation and stream priority.

\textbf{Interference from multiple neighbors.}
With two or more neighbors, summing pairwise increases from Eq.~\eqref{eq:pairwise} degrades to $9.9\%$ median error at four-stage overlap because interference accumulates in two distinct modes.
In Fig.~\ref{fig:predict_accum}(a), adding $\pi_{0.5}$ action-head neighbors yields diminishing slowdowns that flatten (saturating growth), whereas ViT neighbors drive steeper increases climbing past $4\times$ (compounding growth).
Across all 64 stage settings, the third neighbor's marginal slowdown relative to the first falls to $0.60\times$ and $0.74\times$ when adding the two action heads as neighbors, but rises to $1.07\times$ and $1.13\times$ for GR00T~N1.7's ViT and $\pi_{0.5}$'s LLM.
Consistent with compounding growth, kernel traces on RTX~PRO~6000 show the share of added execution time spent waiting for kernel launches rising from $42\%$ to $66\%$ from two- to four-stage overlap.
A single summed pressure therefore cannot determine multi-neighbor slowdown.

We model each mode with a separate term.
Assigning each stage setting saturating parameters ($u_j, s_i$) and compounding parameters ($w_j, g_i$), the slowdown under neighbor set~$N$ is
\begin{equation}
\sigma_i(N) = 1 + s_i(1 - e^{-U}) + g_i(e^{W} - 1),
\label{eq:multistage}
\end{equation}
where $U = \sum_{j \in N} u_j$ and $W = \sum_{j \in N} w_j$.
The first term saturates toward~$s_i$ while the second compounds superlinearly, independently of overlap order, cutting four-stage median error on H100 in half to $4.9\%$.

\textbf{Stream Priority.}
As Fig.~\ref{fig:predict_accum}(b) shows, running an urgent stage on a high-priority CUDA stream provides stronger protection as overlap grows at a modest cost to normal-priority neighbors: relative to all-normal execution, latency shifts minimally with one neighbor but reaches $0.73\times$ (prioritized) versus $1.14\times$ (others) with three neighbors.
In severe batch-1 overlaps---such as $\pi_{0.5}$'s action head alongside three $\pi_{0.5}$~LLMs---priority cuts slowdown from $11.4\times$ to $4.8\times$.

Because high-priority kernels take scheduling precedence as SMs become available, a high-priority stream avoids compounding launch delays and removes the compounding term.
Two-stage overlaps reuse Eq.~\eqref{eq:pairwise} with high-priority sensitivity~$a_i^{H}$, while multi-neighbor overlaps reduce to a single saturating curve over the summed pairwise pressure $P = \sum_{j \in N} p_j$:
\begin{equation}
\sigma_i^{H}(N) = 1 + c_i^{H}(1 - e^{-P / b_i^{H}}).
\label{eq:highprio}
\end{equation}
To capture the extra delay shifted onto normal-priority neighbors, we replace two parameters in Eq.~\eqref{eq:multistage}'s compounding term: a high-priority neighbor~$j$ exerts~$w_j^{H}$ instead of~$w_j$, and a normal-priority stage~$i$ overlapping with it uses~$g_i^{L}$ instead of~$g_i$.
Because of this trade-off, Section~\ref{sec:design} favors the high-priority slot for urgent stages and relies on simulation to decide actual slot placement.

\takeaway{Multi-neighbor interference combines a saturating term and a compounding term. A high-priority stream removes the compounding term to shield urgent stages at modest cost to normal-priority neighbors.}

\begin{figure*}[t]
    \centering
    \includegraphics[width=\textwidth]{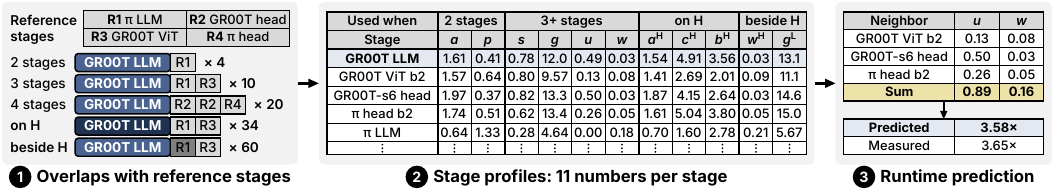}
    \caption{Reference-stage profiling and runtime prediction workflow using four references (R1--R4). (1)~Offline, each stage setting overlaps only with R1--R4 across normal and high-priority (\emph{H}) setups. (2)~Fitting builds a per-setting parameter table for two-stage, multi-neighbor, and priority overlaps. (3)~At runtime, slowdown for unmeasured neighbor sets is predicted directly from table entries (b2: batch size~2; s6: 6 denoising steps).}
    \label{fig:predict_flow}
\end{figure*}

\subsection{Reference Stage Profiling}
\label{sec:predict-profile}

Because Eqs.~\eqref{eq:pairwise}--\eqref{eq:highprio} separate target sensitivities from neighbor pressures, we avoid measuring millions of combinations by fixing a small pool of reference stages as a shared ruler and profiling every other setting solely against them (Fig.~\ref{fig:predict_flow}(1)--(2)).

\textbf{Reference Calibration.}
Separating saturating and compounding sensitivities requires at least one reference per mode.
We select one compounding and one saturating batch-1 stage from each initial model to form four references (R1--R4 in Fig.~\ref{fig:predict_flow}(1)), measure overlaps exclusively among them across normal and high-priority streams (201~runs), and jointly solve for their parameters via least-squares fitting.

\textbf{Per-Stage Profiling.}
With R1--R4 fixed, each of the remaining 60 stage settings is profiled solely against them across normal, high-priority (\emph{on~H}), and alongside a high-priority neighbor (\emph{beside~H}) setups (128~runs per setting; Fig.~\ref{fig:predict_flow}(1)).
Each overlap determines the target's sensitivities from its own slowdown and its pressures from the references' slowdowns, populating the 11-parameter table in Fig.~\ref{fig:predict_flow}(2) with one row per batch size.
Profiling all 64 settings takes 7,881~runs in total ($201 + 60 \times 128$), $492\times$ fewer than the 3.88~million combinations of exhaustive four-stage measurement with priority.

\textbf{Scaling to New Models and GPUs.}
Variants of existing architectures (fine-tuned weights, camera counts, or denoising steps) reuse the existing references and simply append new rows to Fig.~\ref{fig:predict_flow}(2).
When onboarding a new VLA architecture ($\pi_0$, XR0, GR00T~N1.5, or SmolVLA), we add two of its batch-1 stages to the reference pool so self-overlaps among robots running the new model are accurately captured.
Prior measurements are reused, and only overlaps involving the new references are measured incrementally (evaluated in Section~\ref{sec:eval}).
As Fig.~\ref{fig:predict_overlap_pairs} indicates, moving to a new GPU generation requires re-profiling only the table values while keeping the equation forms unchanged.

\takeaway{Calibrating each stage setting solely against a small reference pool builds an 11-parameter profile at orders-of-magnitude lower cost than exhaustive profiling, and extends incrementally to new VLA architectures.}

\subsection{Runtime Prediction}
\label{sec:predict-runtime}

At runtime, the predictor evaluates any unseen overlap directly from the profile table (Fig.~\ref{fig:predict_flow}(2)); for instance, Fig.~\ref{fig:predict_flow}(3) predicts a $3.58\times$ slowdown against a measured $3.65\times$ for an unmeasured four-stage overlap by summing neighbor $u, w$ entries and evaluating Eq.~\eqref{eq:multistage}.

Because asynchronous stage starts and completions change a running stage's neighbors---and thus its predicted slowdown~$\hat{\sigma}_i$---mid-execution, \sysname{} tracks completion times with a lightweight \emph{progress tracker}.
Each active stage maintains its remaining standalone time~$r_i$ (initialized to its standalone duration) and advances at instantaneous rate $1/\hat{\sigma}_i$.
On each stage start or completion after elapsed time~$\Delta t$, the tracker updates $r_i \leftarrow r_i - \Delta t / \hat{\sigma}_i$ and recomputes~$\hat{\sigma}_i$ for the new overlap set, yielding an expected remaining wall-clock time of $r_i \hat{\sigma}_i$.
Stepping event by event lets Section~\ref{sec:design} simulate finish times for both running and candidate stages.
Each formula evaluation takes about $1\,\mu\text{s}$ via table lookups and scalar arithmetic, keeping simulation overhead negligible relative to tens of milliseconds of stage execution.   
\section{Interference-Aware Multi-GPU Scheduling}
\label{sec:design}

\begin{figure}[t]
    \centering
    \includegraphics[width=\columnwidth]{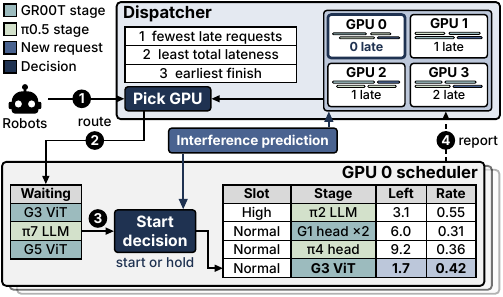}
    \vspace{-4pt}
    \caption{Architecture of \sysname{} with a shared interference predictor. The dispatcher selects a GPU via shadow models~(1) and routes each request~(2). Each local scheduler launches or holds stages across four slots~(3) and reports stage events back~(4). In the slot table, \emph{Left} is remaining standalone time (ms) and \emph{Rate} is progress speed (inverse predicted slowdown).}
    \label{fig:sched_overview}
\end{figure}

\subsection{System Overview}
\label{sec:design-overview}

\sysname{} builds on the offline profiles and interference predictor of Section~\ref{sec:prediction} to serve heterogeneous VLA models online across multiple GPUs, maximizing served robots while meeting every variant's latency SLO. With every model variant replicated across GPUs (Section~\ref{sec:design-inter}), any GPU can serve any arriving request, separating online scheduling into two coordinated decisions: where each request runs and when its stages launch.

Fig.~\ref{fig:sched_overview} shows this two-level architecture. A central dispatcher selects a GPU for each arriving request~(1) and routes it immediately~(2). Each local scheduler executes requests stage by stage, deciding when and on which slot to launch waiting stages~(3), and reports stage starts and ends back to keep the dispatcher's view current~(4). Both components simulate candidate schedules with the interference predictor and pick the option with the fewest predicted deadline misses. Fig.~\ref{fig:design_timeline} illustrates how these decisions play out in a measured trace, whose markers we reference below.

\subsection{Intra-GPU Stage Scheduler}
\label{sec:design-intra}

Once a request reaches a GPU, the local scheduler balances two competing goals: overlapping stages keeps the GPU utilized, while excessive interference can push running requests past their deadlines. \sysname{} manages this trade-off through asynchronous execution slots, dynamic stage-level batching, and interference-aware start decisions.

\textbf{Asynchronous Execution Slots.} Stage durations vary widely across heterogeneous VLA models and stages. In lockstep designs such as Robion~\cite{adamopoulos2026robion}, paired streams start together, so a stream that finishes early waits for its partner. To avoid this wait, \sysname{} executes stages on independent CUDA streams called \emph{slots}, each running one stage (or batched stage) at a time. Slots operate asynchronously without binding to fixed models or requests: an idle slot starts the next ready stage without waiting for running stages to finish---as $G_3$ does upon arrival in Fig.~\ref{fig:design_timeline}(2)---and stages of the same request can run on different slots. To shield urgent requests from neighboring interference (Section~\ref{sec:predict-multi}), each GPU exposes four slots: one high-priority slot, favored first for urgent stages, and three normal-priority slots, with actual slot assignment decided by simulation below.

\textbf{Dynamic Stage-Level Batching.} Under high load, batching requests that need the same stage reduces per-request GPU work, but waiting to accumulate a batch adds delay that tight robot deadlines cannot absorb, and heterogeneous models diverge across stages, making end-to-end batches impractical. \sysname{} therefore batches independently at each stage, opportunistically grouping requests already waiting for the same stage without delaying any request. Under interference, however, batching is not always beneficial: stages where batching saves little time while lengthening a high-pressure stage (e.g., $\pi_{0.5}$'s LLM) are excluded, and any batch predicted to make an otherwise on-time request miss its deadline is skipped.

\textbf{Interference-Aware Start Decision.} Whenever a request arrives or a stage completes, the scheduler decides whether to launch a waiting stage using a single prediction-based rule. Waiting stages are ordered by remaining slack until their SLO deadline (time left minus remaining standalone execution time) so urgent requests are evaluated first. Using the progress tracker (Section~\ref{sec:predict-runtime}), the scheduler simulates launching the most urgent candidates alongside currently running stages across available slots---omitting the rest of the queue to keep overhead low---and chooses the option with the fewest predicted deadline misses.

When all deadlines remain safe, the scheduler allows overlap even under slowdown: in Fig.~\ref{fig:design_timeline}(3), $G_2$'s action head overlaps two or three stages and takes $37.1\,\text{ms}$ ($3.9\times$ standalone), yet finishes $4.9\,\text{ms}$ before its deadline~(5). Conversely, if a running request nears its deadline and launching now raises deadline-miss risk, the scheduler temporarily holds the launch and leaves the slot idle. Fig.~\ref{fig:design_timeline}(4) shows this per-stage decision as $G_3$'s ViT starts~(2): $\pi_3$'s high-pressure LLM is held on the free high-priority slot while $G_2$'s action head runs near its deadline.

\subsection{Inter-GPU Dispatcher}
\label{sec:design-inter}

Because server GPUs in our target cluster can host all active VLA variants together, \sysname{} replicates every model variant on every GPU so that any GPU can serve any request. With all GPUs interchangeable, the dispatcher places each arriving request where it causes the fewest SLO violations.

\textbf{Shadow-Model Dispatch.} Simply counting in-flight requests per GPU is insufficient for SLO-aware placement: two GPUs with equal request counts can face very different interference depending on whether they are running low-pressure stages or about to launch a high-pressure stage such as $\pi_{0.5}$'s LLM. Meanwhile, polling every GPU on each arrival would add communication latency.

\begin{figure}[t]
    \centering
    \includegraphics[width=\columnwidth]{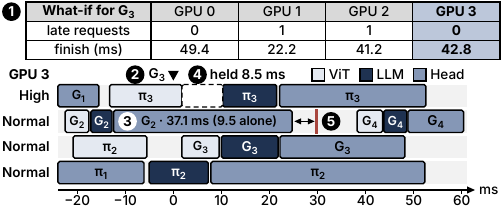}
    \vspace{-4pt}
    \caption{Measured execution trace on GPU~3 ($t=0$: $G_3$ arrival). The dispatcher routes $G_3$ to GPU~3 with zero predicted SLO misses~(1), where it starts promptly on an idle slot~(2). Under overlap, $G_2$'s action head slows down yet meets its deadline~(3,~5), while $\pi_3$'s high-pressure LLM is held on a free slot as $G_2$ nears its deadline~(4).}
    \label{fig:design_timeline}
\end{figure}

The dispatcher therefore maintains a \emph{shadow model}---a lightweight in-memory replica of each GPU's schedule---updated asynchronously from dispatched requests and stage-event reports (Fig.~\ref{fig:sched_overview}(4)). On each arrival, the dispatcher inserts the request into a copy of every shadow model, simulates the resulting schedule with the interference predictor, and ranks GPUs by the fewest predicted late requests (SLO misses), then the least total lateness, and finally the earliest finish time of the new request. Consequently, it does not always choose the GPU that finishes the new request earliest: in Fig.~\ref{fig:design_timeline}(1), GPU~1 would finish $G_3$ sooner ($22.2\,\text{ms}$) but with one predicted SLO miss, so the dispatcher routes $G_3$ to GPU~3 ($42.8\,\text{ms}$), where all requests meet their SLOs. Once chosen, the request is dispatched immediately without queueing or reordering, leaving stage launch timing to the local scheduler.

\textbf{Lightweight Dispatch.} Because dispatch time adds directly to end-to-end latency, simulation must stay lightweight. Crucially, the dispatcher aims to rank GPUs reliably relative to one another rather than predict exact absolute finish times. To keep simulation fast, \sysname{} applies two optimizations. First, each simulation considers only already-arrived requests without modeling future arrivals; while finish times are optimistic, evaluating all GPUs on the same basis suffices for ranking. Second, shadow copies launch ready stages greedily without searching launch options or holding stages: GPU selection compares per-GPU congestion and interference at a coarse level, whereas fine-grained launch timing and holding are handled locally using live state right before execution. Omitting the local search avoids inflating dispatch latency on the critical path, and running the per-GPU simulations in parallel further keeps dispatch overhead small relative to tens of milliseconds of stage execution (Section VI-B).

\section{Evaluation}
\label{sec:eval}

\subsection{Experimental Setup}
\label{sec:eval_setup}

\textbf{Platform, Workloads, and SLOs.}
\sysname{} runs in BF16 PyTorch~2.7.1 with per-stage \texttt{torch.compile} CUDA graphs, one scheduler per GPU, and one dispatcher on two four-GPU servers: NVIDIA H100 SXM 80\,GB and NVIDIA RTX~PRO~6000 96\,GB.
We evaluate the eight Section~\ref{sec:analysis} variants (base, fine-tuned, camera-count, step; 2:1:1:1 per model) on $\pi_{0.5}$-only, GR00T N1.7-only, and a 2:1 mix (GR00T N1.7:$\pi_{0.5}$) that balances GPU time on both platforms. Robots send 2\,Hz open-loop requests ($\pm$10\% jitter, random starts). To stay no slower than onboard inference, each SLO equals its 200-run mean Jetson AGX Thor latency minus 5.2\,ms Wi-Fi~7 delay ($8.4 - 3.18$\,ms~\cite{jiang2026vlaperf}, as in Robion~\cite{adamopoulos2026robion}): 54.7/54.8/71.0/75.9\,ms (GR00T N1.7) and 116.6/117.0/86.7/89.2\,ms ($\pi_{0.5}$), in variant order. Both platforms use the same SLOs.

\textbf{Metrics.}
Following Robion~\cite{adamopoulos2026robion}, we set the SLO attainment
threshold to 98\%.
A system sustains a fleet size if the SLO attainment of every variant,
averaged over ten 30\,s trials, meets this threshold.
Late requests are not dropped and count as misses.
We report \emph{serving capacity}, the largest fleet size sustained before the first failure, searched in steps of 5 robots (single-model) or 3 (mixed).
We sample SM utilization as in Section~\ref{sec:analysis}.

\textbf{Baselines.}
We compare \sysname{} against two baselines.
Even split (static assignment) and JSQ (join-the-shortest-queue; fewest
in-flight requests) run one request at a time per GPU, without stage overlap. \sysname
uses 4 slots per GPU and max batch size 4 per stage.

\begin{figure}
    \centering
    \includegraphics[width=1\linewidth]{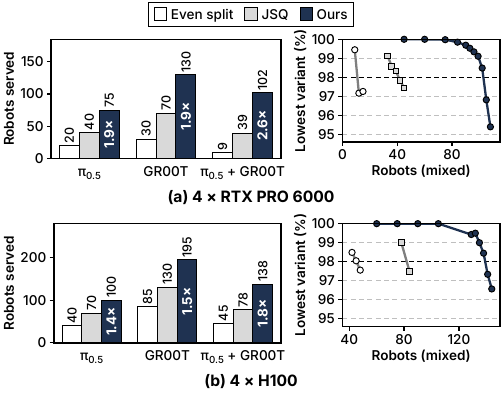}
    \caption{Serving capacity and SLO attainment on (a)~four RTX PRO 6000 and (b)~four H100 GPUs.
    Each panel shows max robots served at $\ge$98\% per-variant SLO attainment (left) and minimum-variant SLO attainment under the mixed workload (right; dashed line: 98\%).
    On mixed load, \sysname{} serves $2.6\times$ and $1.8\times$ as many robots as the strongest baseline.}  
    \label{fig:eval_capacity}
\end{figure}

\subsection{End-to-End Serving Performance}

\textbf{Serving Capacity.}
\sysname{} achieves the highest serving capacity across all three
workloads on both platforms (Fig.~\ref{fig:eval_capacity}).
Compared with JSQ, the stronger baseline in every workload,
\sysname{} serves $1.86$--$2.62\times$ as many robots on
RTX PRO 6000 and $1.43$--$1.77\times$ as many on H100.
Under mixed workloads, JSQ sustains roughly as many
robots as under the $\pi_{0.5}$-only workload.
\sysname{} maintains 100\% SLO attainment across all model variants
at 60 robots on RTX PRO 6000 and 105 on H100, well beyond JSQ's
mixed-workload capacity of 39 and 78
(Fig.~\ref{fig:eval_capacity}, right).
All reported results include dispatch overhead, which ranges
from 0.4 to 0.8\,ms per request at the median, less than
1.5\% of the tightest SLO.

\begin{figure}[t]
    \centering
    \includegraphics[width=1\linewidth]{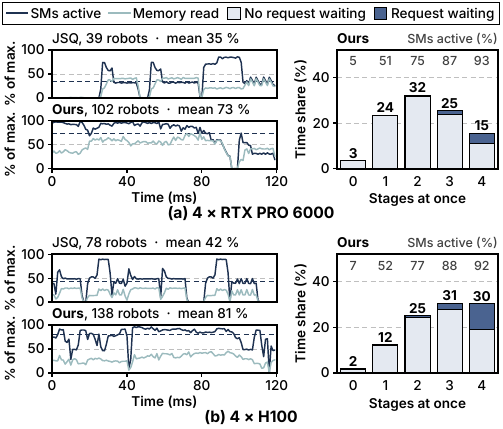}
    \caption{GPU utilization and concurrency under mixed workloads on (a)~four RTX PRO 6000 and (b)~four H100 GPUs.
    Each panel shows 120\,ms single-GPU traces of SM activity and memory read bandwidth (left), and serving-time fraction by concurrent stage count under \sysname{} (right). Dark segments mark waiting requests; the top row reports mean SM activity per level.}
    \label{fig:eval_util}
\end{figure}

\textbf{SM Utilization.}
The baselines leave substantial SM capacity idle even near
their serving limits.
Under JSQ, a request waits until the preceding requests on its GPU
complete, even though the running stage keeps only about half of
the SMs active.
\sysname{} exploits this idle capacity by overlapping stages
for most of the serving time.
As concurrency increases from one to four stages, SM activity
rises from roughly 50\% to over 90\% on both platforms
(Fig.~\ref{fig:eval_util}, right).
Most queueing under \sysname{} occurs when all four execution
slots are occupied.
At their respective serving capacities, \sysname{} achieves
roughly twice the SM activity of JSQ on both platforms
(Fig.~\ref{fig:eval_util}, left).
While SM activity exceeds 90\% with four concurrent stages,
memory read activity remains below 56\% on average.
This observation suggests that stage overlap does not saturate
DRAM read bandwidth.

\textbf{Platform Sensitivity.}
The benefit of reducing queueing is particularly pronounced
on RTX PRO 6000.
Under identical latency SLOs, longer execution times on
RTX PRO 6000 leave less slack for queueing.
A GR00T N1.7 request can tolerate waiting for a full
$\pi_{0.5}$ execution on H100 but not on RTX PRO 6000.
By allowing requests to make progress concurrently when
predicted interference permits, \sysname{} alleviates this
constraint, helping explain its larger relative capacity
gains on RTX PRO 6000.

\begin{figure}[t]
    \centering
    \includegraphics[width=1\linewidth]{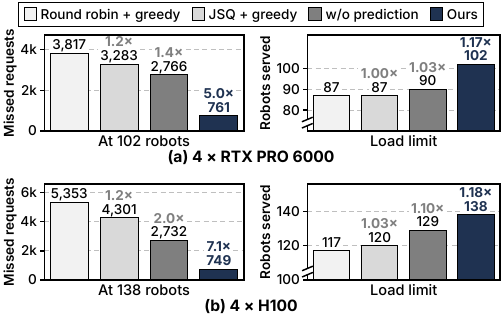}
    \caption{Ablation of interference prediction and scheduling under mixed workloads on (a)~four RTX PRO 6000 and (b)~four H100 GPUs.
    Each panel shows SLO misses at \sysname{}'s capacity (left) and maximum sustainable fleet size (right).
    Multipliers are relative to round robin with greedy scheduling.}
    \label{fig:eval_ablation}
\end{figure}

\subsection{Ablation Study}
\label{sec:eval_ablation}

To quantify how much each design component contributes to SLO attainment and serving capacity, we evaluate four configurations on the 2:1 mixed workload (GR00T N1.7:$\pi_{0.5}$) on both platforms, with the same ten 30\,s trials and matched seeds.
All four configurations share four slots per GPU, a maximum batch size of 4 per stage, and a high-priority slot, so every configuration overlaps stages.
Round robin + greedy selects GPUs in round-robin order and dispatches requests in arrival order onto any free slot.
JSQ + greedy instead selects the GPU with the fewest in-flight requests.
The w/o prediction configuration adds our deadline-aware local scheduler and shadow-model dispatcher but assumes a slowdown of 1 for every overlap, and \sysname{} adds slowdown prediction.
The effect of overlap itself appears in Fig.~\ref{fig:eval_capacity} and Fig.~\ref{fig:eval_ablation}, where capacity rises from 39 to 87 robots on RTX PRO 6000 and from 78 to 120 robots on H100 between JSQ and JSQ + greedy.

On both platforms, each component reduces deadline misses and expands serving capacity, and \sysname{} is the only configuration meeting the 98\% SLO threshold at its capacity (102 robots on RTX PRO 6000 and 138 on H100).
At these loads (Fig.~\ref{fig:eval_ablation}, left), Round robin + greedy misses 3,817 requests on RTX PRO 6000 and 5,353 on H100 (about 6\% each), whereas \sysname{} misses 761 and 749 (about 1\%).
The reduction is 5.0$\times$ on RTX PRO 6000 and 7.1$\times$ on H100, and slowdown prediction alone cuts w/o prediction's misses by 3.6$\times$ on both platforms.
Serving capacity (Fig.~\ref{fig:eval_ablation}, right) rises from 87 to 102 on RTX PRO 6000 and from 117 to 138 on H100, 1.17$\times$ and 1.18$\times$ that of Round robin + greedy.
Slowdown prediction contributes 12 of the 15 robots gained on RTX PRO 6000 and 9 of the 21 gained on H100, where deadline-aware scheduling without prediction contributes another 9.
Prediction earns these robots at the tail rather than the median.
On H100 at 138 robots, it lowers four-stage overlap time from 37.7\% to 30.8\%, leaving median latency/SLO near 0.6 while pulling p98 from 1.05 to 0.96, within the deadline.

\begin{figure}
    \centering
    \includegraphics[width=1\linewidth]{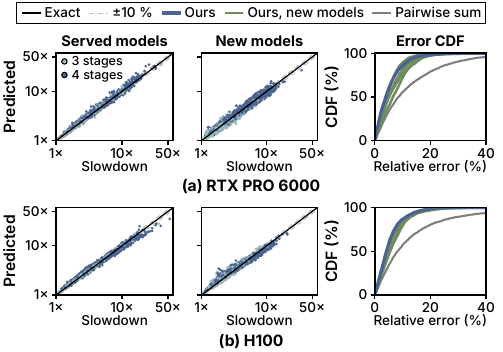}
    \caption{Slowdown prediction accuracy on unseen three- and four-stage
overlaps on (a)~RTX~PRO~6000 and (b)~H100.
Each row shows predicted vs.\ measured slowdown for served (left)
and new models (center), with $\pm10\%$ dashed bounds, and the
relative error CDF (right).
\sysname{} (Ours) keeps median relative error at most 6.5\%
for both model groups.}
    \label{fig:pred_acc}
\end{figure}

\subsection{Prediction Accuracy and Profiling Cost}
\label{sec:eval_pred}

\textbf{Accuracy on Serving Models.}
\sysname{} predicts slowdown with a median relative error below
5\% on both GPU platforms on an independent test set.
We evaluated three- and four-stage overlaps involving multiple
non-reference stages under different stream priorities.
On both platforms, approximately 86\% of predictions fell within
$\pm10\%$ of measured slowdowns (Fig.~\ref{fig:pred_acc}).
\sysname{} also roughly halved the median relative error
compared with Pairwise sum, which sums measured pairwise
slowdown increases.
This improvement highlights the importance of modeling
nonlinear interference accumulation.

\textbf{Accuracy on New Models.}
Even for newly added VLAs, \sysname{} keeps the median relative
error to at most 6.5\% on both GPU platforms
(Fig.~\ref{fig:pred_acc}).
Using the profiling procedure described in
Section~\ref{sec:predict-profile}, we independently added four
models ($\pi_0$~\cite{black2025pi0}, XR0~\cite{cai2026xiaomi}, GR00T~N1.5~\cite{nvidia2025groot}, and SmolVLA~\cite{shukor2025smolvla}) to the served set.
Under the same formula, their median relative errors stay within
2.6 percentage points of the served-model errors of 4.2\% on H100
and 4.0\% on RTX PRO 6000.
This consistency shows that the interference model generalizes
beyond the served VLAs without changing the underlying formula.

\begin{figure}[t]
    \centering
    \includegraphics[width=1\linewidth]{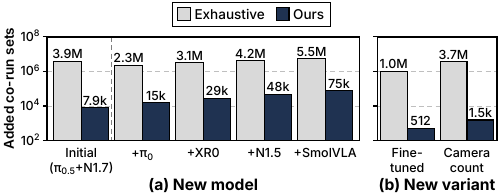}
    \caption{Profiling cost of \sysname{} (Ours) vs.\ exhaustive profiling (log scale).
    (a)~initial two-model setup ($\pi_{0.5}$, GR00T~N1.7) plus cumulative onboarding of four VLA architectures,
    (b)~added cost of a fine-tuned (4 settings) or camera-count (12 settings) variant with existing references fixed.}
    \label{fig:profiling_cost}
\end{figure}

\textbf{Profiling Cost.}
\sysname{} reduces initial profiling time from an estimated
45 days to 2.2 hours on a single H100, a $492\times$ reduction
compared with exhaustive profiling at 1\,s per run
(Fig.~\ref{fig:profiling_cost}).
As new models are added, introducing two reference stages per
model maintains at least a $70\times$ reduction in additional
profiling runs.
New variants require profiling only the modified stages,
reducing additional profiling runs by over $2{,}000\times$.
Consequently, adding a fine-tuned or camera-count variant
requires less than 10 or 30 minutes of profiling, respectively.

\section{Related Work}
\label{sec:related}

\textbf{Interference Prediction.} Modeling co-location slowdowns via victim sensitivity and co-runner pressure originates in CPU warehouse-scale schedulers---notably Bubble-Up~\cite{mars2011bubbleup} and SMiTe~\cite{zhang2014smite}, which calibrate workloads against synthetic stressors. For more than two co-located workloads, Pythia~\cite{xu2018pythia} showed that additive contention overestimates interference by 16--76\% and introduced weighted linear regression, while an empirical multicore model~\cite{zhao2013empirical} expresses degradation as a piecewise-linear function of aggregate pressure. On GPUs, gpulets~\cite{choi2022gpulets} and iGniter~\cite{xu2023igniter} predict DNN co-location slowdown from standalone profiles, and MuxWise~\cite{chen2026muxwise} guards LLM phase multiplexing using worst-case slowdowns. \sysname{} builds on sensitivity--pressure factorization for pairwise overlaps, but extends it with a two-mode nonlinear model (saturating and compounding) for multi-neighbor VLA stages, calibrates against a small pool of \emph{real} reference stages rather than synthetic stressors, and explicitly models CUDA stream priorities to meet tight control SLOs.

\textbf{GPU Sharing Mechanisms.} Static spatial partitioning (e.g., NVIDIA MIG and fixed MPS quotas) limits interference but fragments SM capacity across stages with widely varying SM footprints. Recent dynamic SM partitioning approaches using CUDA Green Contexts---such as Robion~\cite{adamopoulos2026robion} for VLA execution and MuxWise~\cite{chen2026muxwise} for LLM prefill--decode multiplexing---adjust SM allocations at runtime, but still split SMs explicitly between two concurrent streams. Conversely, unguided concurrent execution via CUDA streams avoids SM partitioning yet suffers severe slowdowns (up to $3.7\times$ pairwise and $11.4\times$ under four-stage overlap for batch-1 base stages on H100). \sysname{} combines priority-differentiated multi-stream execution with profile-based interference prediction to share SMs dynamically across up to four asynchronous stages without SM partitioning.
\section{Conclusions}
\label{sec:conclusion}

Serving heterogeneous VLAs on shared GPUs is limited by SM
underutilization and asymmetric interference.
Using reference stage profiling to model how interference accumulates
across concurrent stages, \sysname{} predicts slowdown with a median
relative error of at most 6.5\%.
Guided by these predictions, \sysname{} serves 1.86--2.62$\times$ as
many robots on RTX PRO 6000 and 1.43--1.77$\times$ as many on H100 as
the strongest baseline while meeting per-variant latency SLOs.

\bibliographystyle{bib/IEEEtran}
\bibliography{bib/IEEEabrv,bib/refs}
\printtodolist
\end{document}